\documentclass[%
 reprint,
amsmath,amssymb,
aps, %aps
]{revtex4-2}

\usepackage{graphicx}% Include figure files
\usepackage{dcolumn}% Align table columns on decimal point
\usepackage{bm}% bold math
\usepackage{comment}
\setcitestyle{super}

\begin{document}

\preprint{PRN/123-QED}
\title{%Are $L_0^mT_{50}$ scaling laws empirical or fundamental?
%From $L_0^mT_{50}$ Scaling Laws and Near-Universal Acceleration Factors to Orthogonal Stability Tests for Perovskite Optoelectronics
Near-universal acceleration factors and orthogonal stability tests for Perovskite Optoelectronics
}
%L_0^mT_{50}$ scaling laws and design of accelerated tests for Perovskite Light Emitting Diodes
%Luminance vs. Lifetime Scaling Laws and Design of Accelerated Stability Tests for Perovskite Optoelectronic Devices
%On the $L_0^mT_{50}$ scaling laws and accelerated stability tests for Perovskite Light Emitting Diodes

\author{Pradeep R. Nair}
%\author{et al.}%
 \email{prnair@ee.iitb.ac.in}
%\author{Advaith Kiran Marathi}
\affiliation{ Department of Electrical Engineering, Indian Institute of Technology Bombay, Mumbai, Maharashtra, India 
}%


%\author{students}
%\affiliation{ Department of Electrical Engineering,
% Indian Institute of Technology Bombay, Mumbai, India\\
%\affiliation{
%\affiliation{
 %Third institution, the second for Charlie Author
%\affiliation{%


\date{\today}% It is always \today, today,

\begin{abstract}
Operational lifetime, an important performance metric of perovskite light emitting diodes (PeLEDs), is usually estimated through accelerated tests under various luminances. Multiple experiments indicate that the corresponding acceleration factor ($m$) is nearly universal with $1.5<m<2.0$. However, the physical origins of this scaling exponent are yet to be elucidated and hence the existing accelerated tests are not equipped to explore parameteric degradation and long-term stability. Here, we develop a predictive model for the time dependent evolution of luminance under constant current stress. The model establishes the fundamental nature of the luminance scaling laws and anticipates the near-universal acceleration factors reported in literature. Our results indicate that bimolecular recombination limited operation is key to improve both luminance and operational lifetime. In addition, we identify a set of orthogonal accelerated tests for independent, non-ambiguous exploration of the temporal evolution of key material and device parameters that contributes to the long-term performance degradation in PeLEDs and perovskite solar cells. 

\end{abstract}

\keywords{power consumption, Joule heating, quantum efficiency, }
\maketitle

%\tableofcontents

%\section{\label{sec:intro}Introduction}
\textbf{Introduction}: Stability and operational lifetime are among the top challenges faced by perovskite optoelectronic devices like solar cells and light emitting diodes\cite{scholz2015degradation,wu2025strategies,mirabelli2025interfacial,ye2021operational,gao2024long,zhu2023long,boyd2019understanding,ali2024has}. Several mechanisms like ion migration, material and interface degradation, etc. are understood to cause time dependent performance degradation in such devices. The stability aspects of these devices are typically explored through accelerated tests under various stress conditions. Such tests are then used to estimate the lifetime under operating conditions. Examples include measurement of luminance ($L$) vs. time ($t$) under constant current operation for perovskite light emitting diodes (PeLEDs)\cite{guo2022ultrastable,chen2023highly,cao2018perovskite,xu2019rational,ye2021operational,ali2024has,scholz2015degradation}. The lifetime, defined as the time taken for the luminance to decrease to 50\% of its initial value ($T_{50}$), is measured for several initial luminance levels ($L_0$).  Such accelerated aging tests indicate a unique scaling law\cite{ali2024has,zheng2024ultralow}
\begin{equation}
L_0^mT_{50}=\mathrm{constant} 
\label{eq:LT50}
\end{equation}
where $m$ is known as the acceleration factor. 

\begin {figure} [h!]
  \centering
    \includegraphics[width=0.45\textwidth]{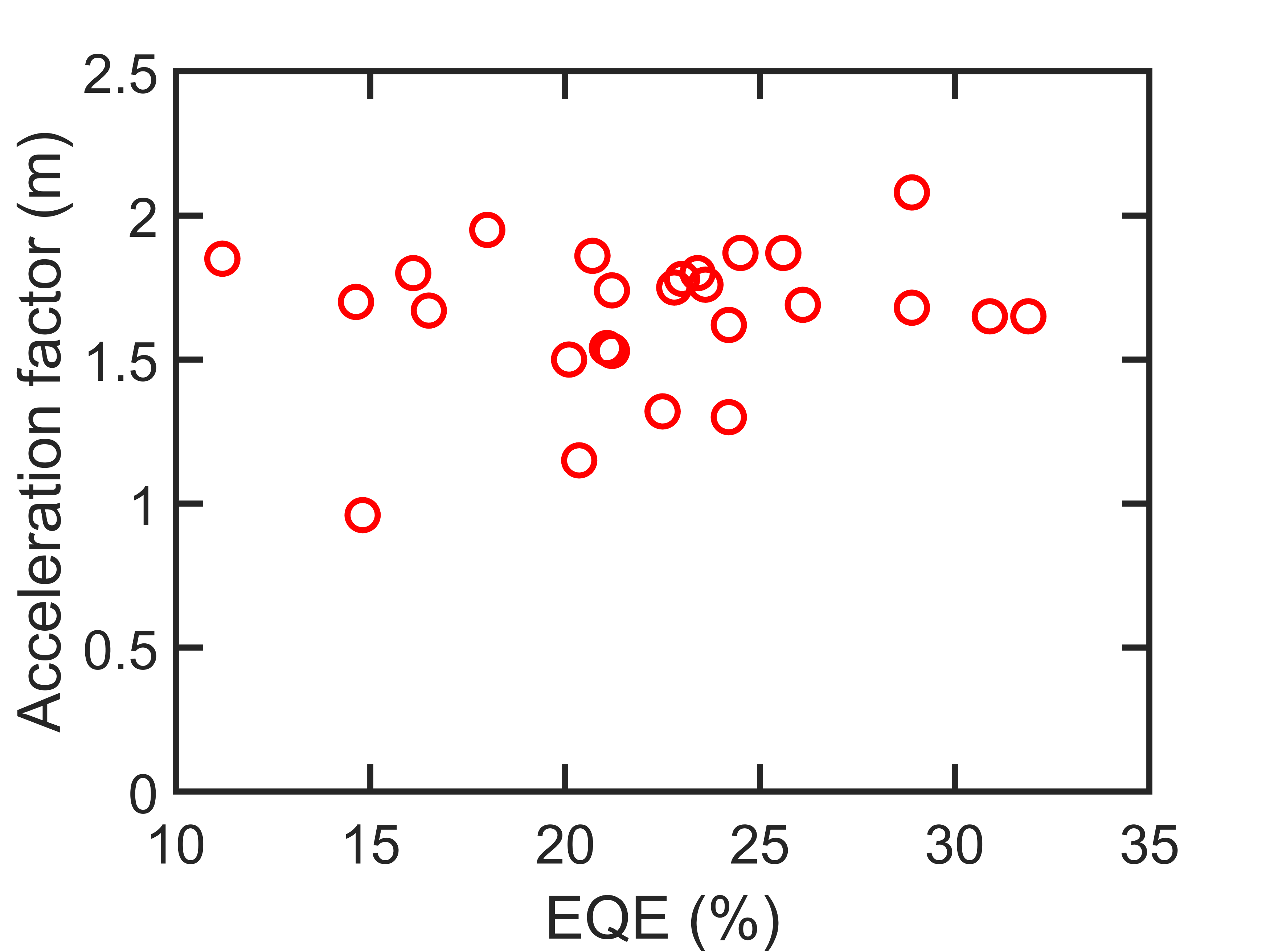}
    \caption{\textit{ Acceleration factors reported in recent literature as a function of corresponding $EQE$. Over a broad range of $EQE$, the experimental reports indicate that $1.5<m<2$. The experimental data and the corresponding references are provided in Table S1, Supporting Information (SI). }}
\label{exp_m}
\end{figure}

Intrigued by the above empirical scaling trends, we explored the recent literature on the possible range of values reported for $m$. Figure \ref{exp_m} shows a compilation of reported $m$ vs. EQE (external quantum efficiency) of PeLEDs from literature. It is evident that while the EQE shows a broad spectrum, curiously, the experimental reports indicate that $1.5<m<2$ for PeLEDs. Given that these experimental results are from different labs, using diverse active materials and processing conditions, it is indeed a surprise that the reported $m$ values are near-universal. These experimental observations allude to the possibility that the dominant physical phenomenon could be similar in these devices. However, in spite of such strong experimental evidence, the functional dependencies between the underlying physical mechanisms and the acceleration factors are yet to be clearly delineated. Existing literature on OLEDs also indicates similar shortcomings\cite{sim2020comprehensive,giebink2008intrinsic}. The knowledge gap is such that it is not evident whether eq. \ref{eq:LT50} is purely empirical or fundamental in nature. This lack of clarity is also due to the fact that experimental luminance decays are rarely explored much beyond their corresponding $T_{50}$.  In addition, apart from an estimate for the $T_{50}$, these accelerated tests are not designed to quantitatively probe/identify the key performance limiting phenomena.

%Given the importance of stability and operational lifetime for PeLEDs, it is evident that there is a critical need to understand the physical origins of scaling laws like eq. \ref{eq:LT50}, and design a protocol for accelerated tests that can monitor the device health. 
Given the importance of stability and operational lifetime for PeLEDs, here we address the following open questions: (i) Is the scaling law given by eq. \ref{eq:LT50} just empirical or more fundamental? (ii) What explains the near-universal nature of experimentally reported $m$ values? (iii) Is it possible to obtain $T_{50}$ estimates under normal operating conditions based on $m$ from accelerated tests under large luminance? and (iv) Is it possible to design a set of orthogonal accelerated tests which help probe material/device degradation in an unambiguous manner? Below, we first show that eq. \ref{eq:LT50} is a fundamental relation and arises from our model predictions that $L$ varies as power law in time. The model predictions are then verified against recent experimental results.  %Specifically, we first provide a physics aware degradation model that predicts eq. \ref{eq:LT50}. This helps identify the dominant recombination mechanism on the basis of experimental values of the acceleration factor $m$. Afterwards, we propose a coherent methodology for the design of accelerated tests to probe the degradation mechanisms in an orthogonal manner.

\begin {figure} [h!]
  \centering
    \includegraphics[width=0.40\textwidth]{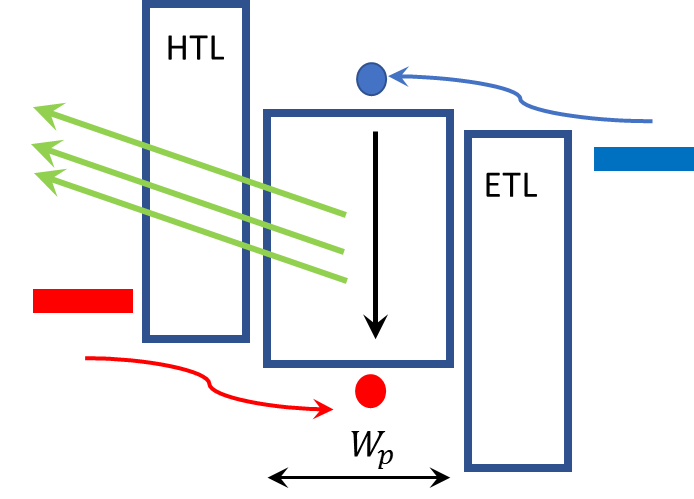}
    \caption{\textit{ Schematic representation of light emission from PeLEDs
     }}
\label{LED}
\end{figure}

%\section{Theory of Luminance decay}
\textbf{Luminance decay}: PeLEDs are heterojunction PIN devices with the perovskite active layer sandwiched between electron transport and hole transport layers (ETL and HTL, respectively. See Fig. \ref{LED}). Under forward bias, carriers injected from the TLs recombine in the perovskite active layer\cite{nair_jpcl2014,nair2025multiphysics}. The luminance is due to the radiative recombination of injected electron hole pairs while other non-radiative recombination processes act as dissipation components. The electron ($n$) and hole ($p$) densities, in general, show a spatial variation in the active layer. 

In typical accelerated tests, the LED is operated at large luminance conditions driven by large currents. Under such conditions, and also in the presence of significant mobile ions\cite{stranks_PRA,nair2025multiphysics,nair2026can}, we have  $n\approx p$. Accordingly, the luminance $L$ of a PeLED is given as  
\begin{equation}
 L \propto k_{2r}n^2W_P\times \eta_{OC} 
 \label{eq:L}
\end{equation}
where $k_{2r}$ is the radiative component of bimolecular recombination, $W_P$ is the perovskite active layer thickness, and $\eta_{OC}$ is the light outcoupling factor. %Typically, the luminance decreases with time under such accelerated tests (under constant current bias) and the parameter $T_{50}$ is estimated for various $L_0$ which, experimentally, has been shown to follow eq. \ref{eq:LT50}.

Equation \ref{eq:L} indicates that luminance reduction happens if any of the parameters $k_{2r}$, $n$, or $\eta_{OC}$ decreases during accelerated tests. Due to the significant amount of power dissipation, the sample temperature could increase under such measurements\cite{nair2025multiphysics}. However, this is a transient phenomenon, and hence the temperature dependence of $k_{2r}$ is not expected to cause sustained reduction in $L$ over long time durations\cite{nair2024acs,nair2025multiphysics}. Similarly, the temperature increase is also not expected to decrease $\eta_{OC}$ over long period of time (unless significant material degradation occurs). This indicates that reduction in the carrier density could be the most important factor that contributes to luminance reduction under constant current operation. 

The current density ($J$) under recombination limited regime is given as\cite{nair2025multiphysics,nair2026can}
\begin{equation}
J=q(k_1n+k_2n^2+k_3n^3)W_P
\label{eq:Jrec}
\end{equation}
where $q$ is the electronic charge. The parameters $k_1$, $k_2$, and $k_3$ denote the coefficients of monomolecular, bimolecular, and Auger recombination, respectively. We have $k_2=k_{2r}+k_{2nr}$, where $k_{2nr}$ is the non-radiative component\cite{Hossain2024,guo2026modulating}. The non-radiative component could be due to recombination through shallow traps, trap assisted Auger recombination, etc. Prior work\cite{nair_exciton,nair2025multiphysics} established that the recombination parameters from transient Photoluminescence measurements can explain the device current-voltage (JV) characteristics through eq. \ref{eq:Jrec}.  

Using eqs. \ref{eq:L} and \ref{eq:Jrec}, the current density $J$ can be restated in terms of $L$ as
\begin{equation}
    J=\alpha_1L^{1/2}+\alpha_2L+\alpha_3L^{3/2}
    \label{eq:JL}
\end{equation}
where the parameters $\alpha_i$ ($i=1,2,3$) depends on the respective recombination coefficients. Under constant current operation, with $dJ/dt=0$, the rate equation that governs the time evolution of $L$ is given as
\begin{equation}
\begin{split}   
(\alpha_1 L^{1/2} & + 2\alpha_2 L+3\alpha_3 L^{3/2}) \frac{dL}{dt} \\ 
& =-2L(L^{1/2} \frac{d\alpha_1}{dt}+L \frac{d\alpha_2}{dt}+L^{3/2} \frac{d\alpha_3}{dt})
\end{split}
\label{eq:dLt1}
\end{equation}

Important insights are readily available from eq. \ref{eq:dLt1}. First, $L$ can vary with time if and only if some of the parameters $\alpha_1$, $\alpha_2$, or $\alpha_3$ show time dependence. Else, under constant current operation, LEDs are expected to maintain a constant $L$. Second, it has been experimentally observed that $dL/dt$ is negative as the luminance decreases with time (although there are a few reports on luminance overshoot during the initial phase). This indicates that some or all of the parameters $\alpha_1$, $\alpha_2$, and $\alpha_3$ should increase with time.  In addition, eq. \ref{eq:dLt1} also indicates that $dL/dt$ increases with $L$ - i.e., the luminance decay will be faster for larger $L$ as observed in almost all experimental results. Eq. \ref{eq:dLt1} also anticipates the possibility of luminance overshoot. Such a phenomenon is evidently possible if some of the recombination parameters show a significant decrease with time\cite{nandal2019ion} (such that the RHS of eq. \ref{eq:dLt1} is positive).\\ 
%\section{Scaling laws and Aging factor}
\textbf{Scaling laws}: As indicated by eq. \ref{eq:dLt1}, luminance decay proceeds through various stages as per the dominant degradation phenomena and recombination process. While a general solution may seem mathematically complex, it is indeed possible to obtain asymptotic solutions for various relevant conditions, as follows. 
As defined, the parameter $k_3$ denotes the coefficient of intrinsic Auger recombination while the effect of trap assisted Auger recombination is included in $k_2$. Accordingly, with $d\alpha_3/dt\approx 0$, eq. \ref{eq:dLt1} for accelerated tests (i.e., large $L$ and $J$) can be restated as 
\begin{equation}
%\begin{split}
J\frac{dL}{dt}\propto -2L(L^{1/2}\frac{d\alpha_1}{dt}+L\frac{d\alpha_2}{dt})
%\end{split}
    \label{eq:dLt2}
\end{equation}
It is evident that the time dependence of the parameters $\alpha_1$ and $\alpha_2$ is central to  luminance decay. These parameters are, in turn, directly proportional to the respective recombination coefficients. Of them, $k_1$ is directly proportional to the density of recombination centers or mid-level traps\cite{PierretADF}. Similarly, $k_{2nr}$ is also influenced by trap density (both the recombination through shallow traps\cite{guo2026modulating,Hossain2024} and trap assisted Auger recombination). Hence, we find that $d\alpha_1/dt$ and $d\alpha_2/dt$ are proportional to $dN_T/dt$, where $N_T$ denotes the trap density.

Trap generation could be due to complex temperature activated processes that involve current/carrier densities. Additional factors which influence trap generation are phase segregation\cite{abhimanyu_JAP2021}, ion migration, power dissipation, local hot spots (and hence the current density), etc. As several of these phenomena are directly related to carrier density or current density, using eqs. \ref{eq:L}-\ref{eq:JL}, we posit
\begin{equation}
    \frac{d\alpha_{1,2}}{dt} \propto L^\beta
    \label{eq:dalp}
\end{equation}
where the parameter $\beta$ is dictated by the underlying physical phenomena. For example, if intrinsic material degradation is the dominant component that contributes to defects, then $\beta \approx 0$. On the other hand, if trap generation rate is directly proportional to $J$ (i.e., similar to the Anode Hole Injection model in dielectric breakdown\cite{chen1985electrical}), then we could have $\beta=1/2$ (when $J$ is dominated by monomolecular process) or $\beta=1$ (when bimolecular recombination dominates). Further, as per the well established reaction-diffusion model in semiconductor reliability\cite{alam2005comprehensive}, trap generation is essentially a bond breaking process which involves carrier density. Here, we have $dN_T/dt \propto e^{-E_A/k_BT}\times n$, where $E_A$ is the activation energy. Consequently, under constant $T$, we have $\beta=1/2$. Typical constant current stability tests involve large power dissipation, and here we expect significant temperature activation (which is influenced by $J$ and hence $n$). Under such conditions, we expect $\beta > 1/2$. We note that existing literature on Organic LEDs also consider several such mechanisms which involve excitons and mobile carriers towards trap/defect generation\cite{sim2020comprehensive,giebink2008intrinsic}.

The asymptotic solution of eqs. \ref{eq:dLt2} and \ref{eq:dalp} is given as 
\begin{equation}
   L^{-(\beta+\gamma)} = c_1t+L_0^{-(\beta+\gamma)} 
   \label{eq:Lbeta1}
\end{equation}
where $\gamma=1/2$ when $d\alpha_1/dt >> d\alpha_2/dt$ and $\gamma=1$ otherwise. Consequently, we arrive at the scaling trends between $L_0$ and $T_{50}$ as
\begin{equation}
   L_0^{(\beta+\gamma)}\,T_{50} =\mathrm{constant} 
   \label{eq:LT50s}
\end{equation}
which indicates that the acceleration factor $m$ is given as 
\begin{equation}
   m =\beta+\gamma 
   \label{eq:m}
\end{equation}

The expected values of $m$ are as follows: When the PeLED ages due to its own inherent material degradation which is independent of $J$ (i.e., $\beta=0$), we find that $0.5<m<1$. On the other hand, with the degradation rate being proportional to $J$, the various possibilities are:  (a) Luminance decay is mainly due to increase in monomolecular recombination. Here, $m=1$ when $J \propto k_1n$ and $m=1.5$ when $J \propto k_2n^2$. (b) Luminance decay is due to an increase in non-radiative bimolecular recombination. In this case, we have $m=1.5$ when $J \propto k_1n$, and $m=2$ when $J\propto k_2n^2$. Further, if degradation is an activated process, then the corresponding values are $1<m<1.5$ when mid-gap states are generated and $1.5<m<2.0$ when non-radiative bimolecular recombination increases. From this, we expect high performance PeLEDs (where $J\propto n^2$), to exhibit $1.5<m<2.0$ - which closely agrees with experimental trends from literature shown in Fig. \ref{exp_m}. 
\begin {figure} [h!]
  \centering
    \includegraphics[width=0.5\textwidth]{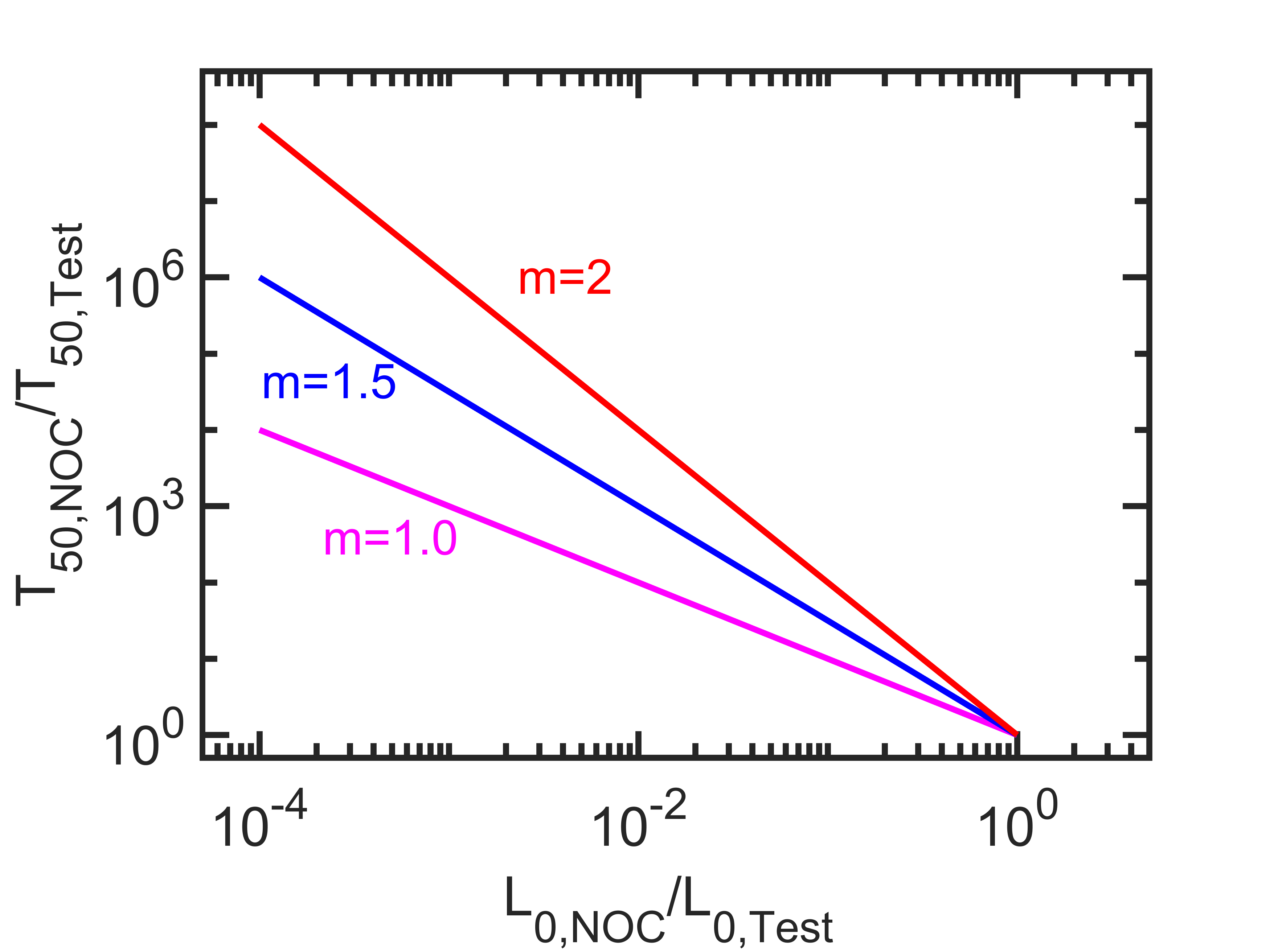}
    \caption{\textit{Influence of predicted $T_{50}$ under normal operating conditions on $m$ and $L_{0}$ of test conditions.
     }}
\label{fig:T50}
\end{figure}

The above analysis indicates that $m$ could be different from the accelerated test conditions to normal operating conditions (NOC). For example, under accelerated test conditions with large $J$, the current could be dominated by bimolecular recombination with $m=2$. At NOC, with much lower drive currents, $m$ could be closer to $1.5$. This can have significant implications in the extrapolated $T_{50}$ under NOC (defined as $T_{50,NOC}$). Figure \ref{fig:T50} shows the influence of test conditions and $m$ on the predicted $T_{50,NOC}$. Here, we find that the predicted lifetimes scale linearly with luminance for devices dominated by monomolecular recombination and generation of mid-gap traps (i.e., for $m=1$). Given the range $1.5<m<2$ for champion PeLEDs, we find that there could be an uncertainty of an order of magnitude in the $T_{50,NOC}$ when the NOC luminance is about 2 orders of magnitude lower than the test conditions (for example, test conditions might have $L_{0,Test}=10^4\,\mathrm{cd/m^2}$ while $L_{0,NOC}=10^2\,\mathrm{cd/m^2}$). Figure \ref{fig:T50} also indicates that device operation under bimolecular recombination limit ($m>1.5$) is essential not only from the perspective of luminance output but also from expected lifetimes. As $m$ is influenced by dominant recombination and degradation mechanisms, it is evident that physics based extrapolations are key to predict the lifetimes under normal operating conditions.

\begin {figure} [h!]
  \centering
    \includegraphics[width=0.5\textwidth]{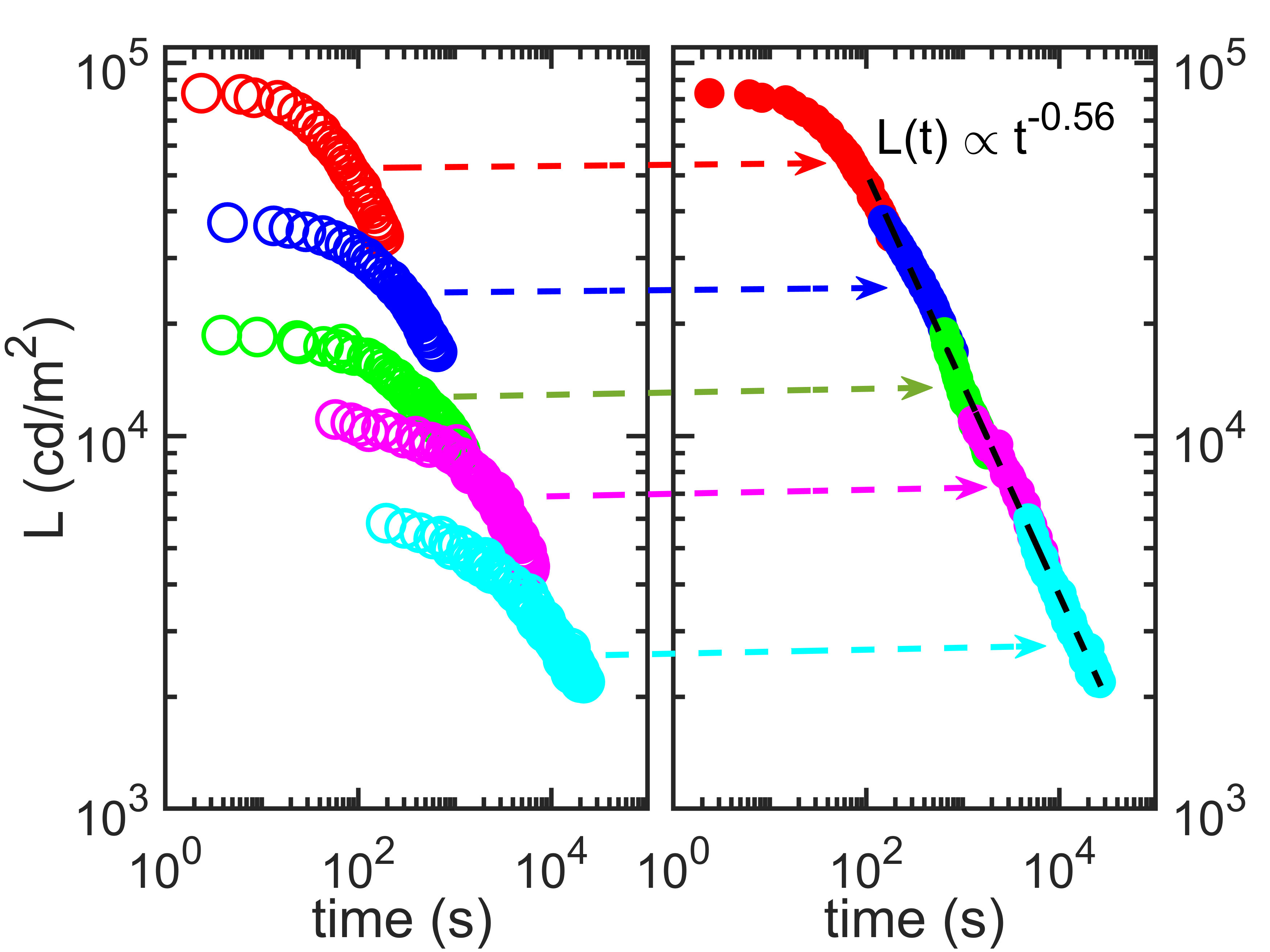}
    \caption{\textit{ Experimental validation of power law transients. The left panel shows individual $L(t)$ transients under constant current stress reported by Zheng et al.\cite{zheng2024ultralow} The right panel shows the long-time transient constructed through merging the respective time shifted individual transients. The black dashed line shows a numerical fit to estimate the power-law time exponent which agrees well with the $m$ values obtained from $T_{50}$ measurements.
     }}
\label{LT}
\end{figure}

\textbf{Experimental validation}: Eq. \ref{eq:Lbeta1} indicates that the luminance varies as a power-law with time during accelerated tests. However, power-law trends are often not readily identifiable from experimental results reported in literature as typical accelerated tests are stopped once the corresponding $T_{50}$ are identified. The lack of direct experimental demonstration of long term power law decays can be addressed using several short term individual decays, as follows: The experimental results shown in Fig. \ref{LT} are from a recent publication\cite{zheng2024ultralow}. It shows $L$ vs. $t$ transients for various initial $L_0$ (left panel). The right panel shows a long-term transient assembled from individual transients. Here, the transient for the largest $L_0$ is considered as is. The time at which its intensity reaches the next largest $L_0$ is identified.  This time delay is added to the next transient. Now a composite transient is created by merging the transient with largest $L_0$ with the time shifted transient with next lower $L_0$. This process is repeated for subsequent data sets to create a long-term transient. Remarkably, the constructed long-term transient exhibits clear power-law trends as predicted by eq. \ref{eq:Lbeta1}, thus broadly validating the analytical model. 

The time exponent obtained from the long-term transient $L(t)$ in Fig. \ref{LT} is $-0.56$, and hence the expected $m=1.78$ (obtained using eqs. \ref{eq:Lbeta1} and \ref{eq:m}). Experimental results from the same publication\cite{zheng2024ultralow} indicate that $m= 1.87$ from $T_{50}$ measurements - again validating the proposed model. Further, as per the model, an observation of $1.5<m<2$ is possible only if the PeLED is dominated by bimolecular recombination. Self-consistent numerical simulation of the dark JV and EQE indicates that this is indeed the case (see SI for details. Numerical simulation methodology is available in prior work\cite{saketh2021ion,sivadas2023ionic,sivadas2021efficiency,raitani2025prospects,nair_acsEL,Hossain2024,agarwal2018performance}). The results shown in Fig. \ref{LT} also highlight the need to report luminance transients for much longer time durations beyond the corresponding $T_{50}$. Our analysis indicates that the time exponent and acceleration factors are indeed complementary and hence could be used to explore the dominant degradation mechanisms.%(see SI for another set of experimental results with $L \propto t^{-0.5}$ decay and $m=1.85$ as the corresponding aging factor).
%\section{Orthogonal Accelerated Tests}

\textbf{Orthogonal stability tests}: $L$ vs. $t$ transients reported in literature have a major limitation. Beyond, the acceleration factor $m$, such transients yield little information on what causes degradation. In addition, multiple degradation phenomena could be simultaneously relevant. Hence, it is imperative to identify a certain set of fundamental performance metrics which could provide unambiguous information regarding the parameteric degradation of recombination coefficients and hence adopt mitigation strategies. Such fundamental performance metrics should be influenced only by material or electronic parameters and not bias or measurement conditions. While built-in voltage of a PN junction diode and open circuit voltage ($V_{OC}$) of a solar cell under recombination limits are examples of such fundamental metrics, luminance and $T_{50}$ are not.

For PeLEDs, it can be shown that the maximum external quantum efficiency ($\mathrm{EQE_{max}}$) and the corresponding current density ($J_{EQE}$) depend only on material and device parameters\cite{nair2026can} (see SI for derivations). Accordingly, we identify the fundamental metrics for PeLEDs as 
\begin{align}
     \mathrm{EQE_{max}} &= \frac{k_{2r}\eta_{OC}}{k_2+2\sqrt{k_1k_3}}
    \label{eq:EQEpeak}\\
%    \end{equation}
%\begin{equation}
         J_{EQE}&=q\frac{k_1}{k_3}\times (k_{2}+2\sqrt{k_1k_3})W_P
     \label{eq:jqe}
\end{align}
Here, the parameters $k_1$ and $k_2$ are directly dependent on defect/trap formation and hence time dependent, while $k_3$ is expected to be almost invariant with time. We note that eqs. \ref{eq:EQEpeak}-\ref{eq:jqe} are well supported by various experimental results from the literature\cite{nair2025multiphysics,nair2026can}. However, as both $EQE_{max}$ and $J_{EQE}$ depend on all recombination coefficients, they are not suited to independently track the respective parametric degradations.  %While the dependence of $k_1$ on defect/trap density is well known, the dependence of $k_2$ on the same is due to the non-radiative bimolecular recombination ($k_{2nr}$) and not the radiative component ($k_{2r}$). Trap assisted Auger recombination is also expected to contribute to $k_{2nr}$ and hence the parameter $k_3$ is expected to be almost invariant.
Interestingly, using eqs. \ref{eq:EQEpeak} and \ref{eq:jqe}, we find
\begin{equation}
       J_{EQE} \times \mathrm{EQE_{max}}=q\frac{k_1}{k_3}\times k_{2r}\,\eta_{OC}\,W_P
       \label{eq:JEQE}
\end{equation}
With $k_{2r}$, $k_{3}$, and $\eta_{OC}$ being almost invariant with time, the product $J_{EQE}\times \mathrm{EQE_{max}}$ is proportional to $k_1$ only. This is a remarkable result as other fundamental metrics like $EQE_{max}$, $J_{EQE}$ and $V_{OC}$ are influenced by all recombination coefficients while the temporal variation of $J_{EQE}\times \mathrm{EQE_{max}}$ is dictated primarily by $k_1$.

The above insight allows us to propose the following scheme: During accelerated tests, use fast JV/EQE measurements to record the maximum EQE and corresponding J (like on-the-fly threshold voltage measurements in semiconductor reliability\cite{islam2007recent}). This allows to study the temporal degradation of $k_1$ using eq. \ref{eq:JEQE}. Once the time evolution of $k_1$ is obtained, eq. \ref{eq:EQEpeak} can be used to estimate the time dependent variation in $k_2$. Any possible drift in the product $k_{2r}\eta_{OC}$ could be accounted for by additional measurements of $L$ at low bias conditions (as indicated by eqs. \ref{eq:L}-\ref{eq:Jrec}). Degradation in transport parameters like mobility could also be explored through appropriately defined critical/threshold voltages\cite{nair2026can}. Evidently, as it is well known that all good solar cells are good LEDs\cite{miller2012strong}, the proposed methodology is applicable for other optoelectronic devices like solar cells and photodetectors.

\textbf{Conclusions}: In summary, here we provide a detailed analysis on the scaling laws associated with accelerated luminance decay transients of PeLEDs. In this regard, our model shows that the luminance scaling laws are more fundamental than just empirical observations. Our analysis correlates the time exponent of luminance decay with the acceleration factors. Further, the model also explains the near-universal nature of acceleration factors reported in literature. In addition, on the basis of the calibrated model and  numerical simulations, we identify  a set of orthogonal measurement protocols which allow independent and unambiguous exploration of key material parameters and hence long term performance degradation. The insights shared in this manuscript could be of broad interest to optoelectronic devices like solar cells, OLEDs, photodetectors, etc.\\

%\section{Conclusions}
\textbf{Acknowledgements}: PRN acknowledges National Center for Photovoltaic Research and Education (NCPRE) IIT Bombay for research facilities.\\

\textbf{Supporting Information}: The contents are: (a) Experimental data and corresponding references for Fig. \ref{exp_m}, (b) Numerical simulations of JV characteristics corresponding to the experimental results shown in Fig. \ref{LT}, and (c) derivation for eqs. \ref{eq:EQEpeak}-\ref{eq:jqe}.

\section*{References}

\bibliography{references}% Produces the bibliography via BibTeX.

\end{document}